%% file: Manuscript.tex
\documentclass[10pt]{article}
\input{style}
\renewcommand{\thebibliography}[1]{\footnotesize\originalbibliography{#1}\setlength{\itemsep}{1.2pt}\setlength{\parskip}{0pt}}
\input{numbers}

\newfloat{algorithm}{tbp}{loa}\floatname{algorithm}{Algorithm}
\title{Coverage-aware routing of agricultural swaths with adjustable endpoints and continuous-curvature turns}
\author{%
\textbf{Wushuai Xue}$^{1}$ \qquad \textbf{Mohsen Jalaeian-Farimani}$^{2,*}$\\[6pt]
\small $^{1}$School of Industrial and Information Engineering, Politecnico di Milano, Piacenza, Italy\\[3pt]
\small $^{2}$Department of Electronics, Information and Bioengineering (DEIB), Politecnico di Milano, Milan, Italy\\[6pt]
\small $^{*}$Corresponding author: Mohsen Jalaeian-Farimani (\href{mailto:mohsen.jalaeian@polimi.it}{mohsen.jalaeian@polimi.it})
}
\begin{document}\maketitle
\begin{abstract}
When an agricultural implement operates continuously across working passes, headland turns, and transfers, the positions at which a vehicle enters and leaves each pass directly couple turning feasibility to whole-field coverage: shifting a contact inward opens room for a forward turn while shortening the straight stroke and transferring edge treatment onto the maneuver. We present a coverage-aware swath routing method for forward continuous-curvature vehicles operating inside mapped field boundaries and around internal obstacles. The planner synthesizes curvature- and curvature-rate-bounded connections across adjustable contacts, certifies continuous vehicle-body clearance, and refines routes via whole-route swept-area accounting that weighs newly covered land against land uniquely treated by replaced motion. Across 40 prospectively sampled European fields spanning convex and non-convex exteriors with and without internal obstacles (0.23--7.12\,ha), the planner produced continuously body-verified routes on all 40 fields and achieved $\ge99\%$ whole-field coverage on 39, with 99.93\% median coverage and a median 10.94 percentage points contributed by non-row motion. Under the evaluated fixed-setback Fields2Cover 2.1.0 configurations with identical physical settings, routes were returned on \baseReturned{}/40 fields, reaching 91.39\% median nominal coverage (0/40 at $\ge99\%$) in stock form and 98.33\% (\baseHigh{}/40 at $\ge99\%$) with an added driven boundary pass, while vehicle-body clearance violations were detected on all \baseUnsafe{} returned routes in both arms. Selecting where a working pass ends therefore requires jointly evaluating the space needed to turn and the land treated along the connected trajectory.
\end{abstract}
\noindent\textbf{Keywords}\quad agricultural robotics, coverage path planning, swath routing, continuous-curvature motion, swept-area modeling

\section{Introduction}
Arable field operations are traditionally planned as parallel working passes joined by headland turns. Yet agricultural coverage is not simply a problem of linking fixed parallel lines: whenever an implement stays active throughout motion, the location at which a vehicle leaves or enters a working pass determines both the space available for turning and the agricultural area treated by the connected motion. Near an oblique border or a concave boundary notch, two pass tips may lie only metres apart while bounded steering rate forces a forward vehicle to advance toward the boundary before its heading rotates appreciably. Pulling the departure and arrival contacts inward creates room for a continuous-curvature turn inside the field, but shortens both straight passes and leaves a border strip whose coverage depends on the turn's swept footprint. Pass direction sharpens this coupling because entering a boundary-adjacent pass from an obtuse approach can require minimal margin whereas exiting into an acute corner forces deep retreat. Internal obstacles create analogous couplings wherever a sweep line breaks into disconnected fragments across an uncultivable hole and requires curved flank transfers. Static transition weights between fixed row indices discard the contact coordinates, headings, and swept-footprint interactions that govern feasibility and coverage.

We develop an integrated coverage-aware swath-routing framework that selects entry and exit contacts along individual swath fragments, constructs forward connections under curvature, curvature-rate, and modeled vehicle-body clearance constraints, and evaluates route modifications by their net effect on whole-field swept coverage. Our reference model (Sections~3 and~5) pairs a circular vehicle body and clearance margin with an always-active 6\,m centered implement between free start and terminal poses at prescribed working and connecting speeds, with zero exterior turning space. Figure~\ref{fig:principle_en} illustrates inward contact adjustment and turning treatment near an oblique border. Specifically, the integrated framework combines three coupled components:
\begin{enumerate}
\item \emph{Contact-compatible fragment routing}, adjusting entry and exit coordinates along individual oriented swath fragments where forward connections succeed while preserving compatible straight interiors.
\item \emph{Kinematically constrained in-field connection and whole-route coverage accounting}, uniting curvature- and curvature-rate-bounded turns, obstacle-flank detours, and continuous vehicle-body clearance certification with whole-route swept-area accounting (Section~4.4) that weighs newly covered land against land uniquely covered by displaced segments during route refinement.
\item \emph{Topology-aware heuristic route construction and prospective evaluation}, combining prioritized transition search and local service refinement across convex, non-convex, and obstacle-containing fields, benchmarked on 40 European fields against evaluated fixed-setback Fields2Cover 2.1.0 configurations.
\end{enumerate}

\illustration{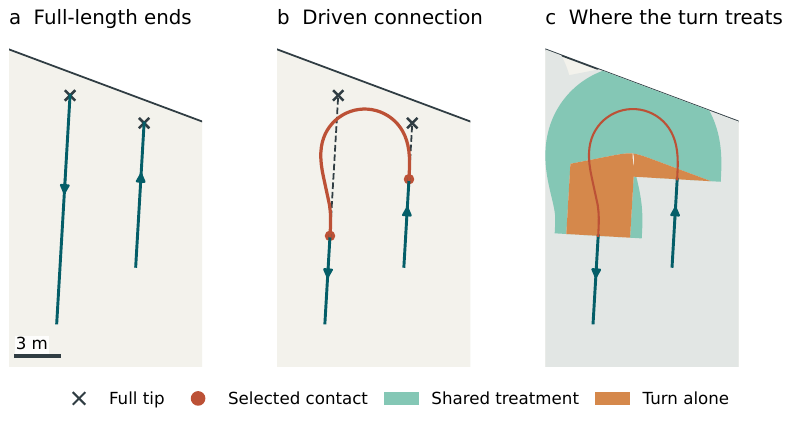}{Swath endpoint adjustment, continuous-curvature connection, and treatment contributed by turning motion on field 10798028. (a) Full-length geometric pass ends near an oblique border (3\,m scale bar). (b) Forward continuous-curvature turn joining contacts shifted inward by 3.87\,m at departure and 9.68\,m at arrival. (c) Swept footprint relative to the rest of the route, distinguishing 28.0\,m$^2$ treated uniquely by this turn from area also swept by other passes.}{.88}

\section{Related work}
Cellular decomposition partitions non-convex domains into sweep-monotone cells for back-and-forth traversal \cite{choset,huang}. In agriculture, Oksanen and Visala compared trapezoidal subdivision with incremental swath selection \cite{oks}, Jin and Tang co-optimized polygon decomposition and sweep direction under headland turning costs \cite{jin}, and Graf Plessen routed non-convex fields with obstacle islands over a fixed lane-and-headland graph allowing controlled headland repetition \cite{plessen}. Rather than routing on a fixed graph with static edge weights, we search directly for feasible interior connections across adjustable pass contacts and propagate contact positions along the sequence.

Curvature-constrained turn generation builds on Dubins paths and clothoid continuous-curvature steering \cite{dubins,steer}. H\"offmann et al.\ formulated a generalized traveling-salesman problem that selects among a finite set of cell-level entry, exit, and intra-cell traversal alternatives while optimizing curvature-constrained routing \cite{curve}, reviewed how track orientation interacts with headland geometry and overlap \cite{review}, and evaluated binary swath routing with optimal-control turns across 193 fields \cite{bremen}. Whereas those cell-level routing choices select among discrete traversal modes per cell, our planner adjusts the along-swath entry and exit coordinates of individual directed swath fragments. Fields2Cover modularizes headland generation, swath creation, ordering, and turn synthesis \cite{f2c}, standardized across stages in Fields2Benchmark \cite{bench}. Moving beyond uniform headlands, Mier et al.\ studied continuous-curvature headland corner trajectories with geometry-dependent border offsets to balance path length against uncovered headland area \cite{head}, while Sun et al.\ allocated dynamic headlands from swath endpoints and turning requirements while optimizing working direction and swath offset \cite{sun2026}. Soitinaho et al.\ combined hybrid A*, analytic steering, and smoothing for obstacle-aware headland turns \cite{realturn}.

These advances highlight that headland geometry, turn synthesis, and pass layout need not remain fixed. Our work differs in its decision variables and coverage accounting: rather than optimizing headland corner trajectories in isolation \cite{head} or global working direction and swath offset under dynamic headland allocation \cite{sun2026}, we couple per-fragment contact selection directly with interior and obstacle-aware routing and whole-route swept-area evaluation. When an implement treats continuously across maneuvers, retracting a pass endpoint shifts border treatment onto the adjoining turn, whereas replacing a connector can uncover a patch elsewhere that relied solely on the displaced path; evaluating route edits against the complete route's swept footprint captures that field-wide net effect.

\section{Problem formulation}
A mapped field comprises a closed exterior polygon \(P\subset\mathbb{R}^2\) and internal obstacles \(\{O_j\}\). Keeping a circular vehicle body of radius \(r\) plus clearance margin \(c\) inside \(P\) and outside every obstacle confines the vehicle center along a trajectory \(\gamma\) of arclength \(L\) to the eroded domain \(M\):
\mathmodel
where \(F\) is the productive domain and \(B_{r+c}\) is the closed disc of radius \(r+c\). Start and finish poses are free in \(M\), with no turning space outside \(P\). Forward continuous-curvature motion with state \(q(s)=(p(s),\psi(s),\kappa(s))\) satisfies
\kinematics
with position \(p\), heading \(\psi\), and curvature \(\kappa\) continuous across all primitive joins within verifier tolerances.

A centered transverse bar of effective width \(w\) continuously treats \(\mathcal T(\gamma)\), yielding whole-field coverage \(C(\gamma)\):
\sweepmath
Connected components of \(F\setminus\mathcal T(\gamma)\) define the largest connected omission, separating concentrated missed pockets from thin border slivers. Because \(w>2(r+c)\), the bar can overhang obstacle edges while \(p(s)\in M\); modeled sweep inside obstacles, \(|\mathcal T(\gamma)\cap\bigcup_j O_j|\), is tracked separately with zero coverage credit.

Repeated treatment is quantified from the geometric overlap of the implement's swept area across elementary operations \(\gamma_1,\dots,\gamma_K\) (individual straight passes, turns or transfers, boundary passes, and supplementary strokes). Clipping each operation's unioned sweep to \(F\) gives \(E_k=F\cap\mathcal T(\gamma_k)\) so self-overlap within one maneuver counts once. With pointwise pass count \(m(x)=\sum_{k=1}^K \mathbf{1}_{E_k}(x)\), unique repeated area \(A_{\rm rep}\) and cumulative excess area \(A_{\rm exc}\) are
\begin{align}
A_{\rm rep}&=\Bigl|\bigcup_{1\le i<j\le K}(E_i\cap E_j)\Bigr|=|\{x\in F:m(x)\ge2\}|,\nonumber\\
A_{\rm exc}&=\sum_{k=1}^{K}|E_k|-\Bigl|\bigcup_{k=1}^{K}E_k\Bigr|=\int_F(m(x)-1)_+\,dx .
\label{eq:exposure}
\end{align}
For segment lengths \(L_j\) at constant role speeds \(v_j\) (1.5\,m/s on straight rows, boundary passes, and supplements; 0.5\,m/s on turns and transfers), modeled operating time is \(T=\sum_j L_j/v_j\). With \(1\,\text{ha}=10^4\,\text{m}^2\), area-normalized metrics are
\begin{equation}
R_{\rm rep}=\frac{100\,A_{\rm rep}}{|F|},\quad
R_{\rm exc}=\frac{100\,A_{\rm exc}}{|F|},\quad
\bar L=\frac{10^4\,L}{|F|},\quad
\bar T=\frac{10^4\,T}{60\,|F|},
\label{eq:norm}
\end{equation}
giving unique repeat \(R_{\rm rep}\in[0,100]\) (\%), cumulative excess \(R_{\rm exc}\ge0\) (\%, which can exceed 100\% when repeated sweeps accumulate across the field), distance \(\bar L\) (m/ha), and operating time \(\bar T\) (min/ha). The design objective is to find routes with certified modeled vehicle-body clearance and \(C(\gamma)\ge0.99\) while favoring shorter modeled operating time \(T\). Because the resulting coupled geometric and routing problem is solved under a finite search budget, the planner operates as a heuristic search guided by the topology-specific invariants and ranking rules in Table~\ref{tab:decision} rather than computing a proven global time optimum.

\section{Integrated coverage-aware swath routing}
One planning framework adapts across four field topologies: A (convex, no holes), B (non-convex, no holes), C (convex exterior with holes), and D (non-convex exterior with holes).

\subsection{From field geometry to oriented pass visits}
Although working width \(w\) is fixed, pass orientation, count, and lateral phase determine how concavities and obstacles fragment interior passes. For angle \(\phi\), heading \(d_\phi=(\cos\phi,\sin\phi)\), and left normal \(n_\phi\), intersecting \(F\) with lines at offsets \(b_i\) yields working intervals \(I_{ij}\) and agricultural bands \(B_{ij}\):
\fragmath
Concavities or holes can split one offset into disjoint intervals; intersecting with \(M\) trims, splits, or removes centerlines while \(B_{ij}\) remains anchored to \(F\) for local deficit tracking and final coverage uses (\ref{eq:sweep}). Across projected span \(h\), row count \(N\) sets pitch \(h/N\); centered grids, phase shifts, and bounded within-strip shifts generate topology-consistent alignments. Non-convex fields seed angles from longest-edge and minimum-width axes plus offsets and screen by uncovered potential, short strokes, and band deficit. Obstacle fields (C, D) pass at most four angle--layout--reserve candidates to routing; convex fields (A) rank regular layouts with deferred headland seams.

\subsection{Adjustable contacts, transition edges, and endpoint reachability}
Driving a pass to its extreme tip in \(M\) near an acute corner or obstacle often leaves too little space to turn forward inside \(M\), whereas inward retreat opens turning room while shortening straight work and reversing direction swaps which end faces the obstruction. Each center-safe fragment \(i\) of length \(\ell_i\) and heading \(\psi_i\) is parameterized as \(p_i(t)=a_i+t d_i\), \(t\in[0,\ell_i]\), defining two opposite directed visits. Arrival contact \(t_i^-\) and departure contact \(t_i^+\) are compatible when
\begin{equation}
t_i^-\le t_i^+,\qquad t_i^-\in I_i^-,\quad t_i^+\in I_i^+,
\label{eq:contact}
\end{equation}
for tip windows \(I_i^-,I_i^+\), enforced on family A by checking \(t_i^+-t_i^-\) above join tolerance during sequential assembly, and on families B--D via core-preserving disjoint windows \(I_i^-=[0,e_i]\) and \(I_i^+=[\ell_i-e_i,\ell_i]\) with \(e_i=\min(e,\ell_i/4)\). In all families, \((t_i^-,t_i^+)\) fixes the driven straight pass \(p_i([t_i^-,t_i^+])\). A verified transition edge
\begin{equation}
e_{ij}=\bigl(i,\,j,\,t_i^+,\,t_j^-,\,u_{ij},\,c_{ij}\bigr)
\label{eq:edge}
\end{equation}
binds selected contacts to forward controls \(u_{ij}\) inside \(M\) and incremental time-adjusted cost \(c_{ij}\), testing direct and symmetric analytic turns before general pose-to-pose steering and asymmetric trims.

\paragraph{Proposition 1 (terminal clearance condition).}
Let \(v\) be an outward unit normal of \(\operatorname{conv}(F)\) with support \(h_v\), \(\delta=h_v-r-c-v\cdot p_0\) the outward center slack at zero-curvature departure pose \(p_0\), and \(\alpha\) the angle between initial heading and \(v\). Bounding heading rotation over \(s\) metres by \(\sigma_{\max}s^2/2\) yields
\begin{equation}
s\cos\!\left(\min\{\pi,\alpha+\sigma_{\max}s^2/2\}\right)\le\delta .
\label{eq:runway}
\end{equation}
\emph{Proof.} From \(\kappa(0)=0\) and \(|\kappa'|\le\sigma_{\max}\), \(|\kappa(u)|\le\sigma_{\max}u\) on \([0,s]\), bounding the tangent angle to \(v\) by \(\min(\pi,\alpha+\sigma_{\max}s^2/2)\). Monotonicity of \(\cos\) on \([0,\pi]\) lower-bounds outward displacement over \([0,s]\), while \(\delta\) upper-bounds displacement inside \(M\). Violating (\ref{eq:runway}) for any \(s\) up to the Euclidean endpoint distance rules out \(p_0\); reversing the terminal tangent gives the arrival condition. Equation~(\ref{eq:runway}) provides a necessary condition for endpoint reachability that identifies poses requiring inward retreat prior to steering synthesis.

\subsection{Continuous-curvature steering, clearance certification, and detours}
To avoid steering discontinuities, primitives match curvature across joins and enforce \(\kappa=0\) at straight-pass interfaces. A primitive of length \(\ell\), initial curvature \(k\), and constant slew \(\sigma\) integrates over \(u\in[0,\ell]\) as
\clothoid
unifying lines, circular arcs, and clothoids. Because signed boundary distance is 1-Lipschitz, subtracting an analytic curve-to-chord deviation bound from signed clearance lower bounds along the chords certifies continuous center clearance \(\ge r+c=1.5\)\,m relative to \(P\) and all \(\{O_j\}\) (Figure~\ref{fig:curvature_en}). Obstacle-free branches (A, B) steer directly between contacts; on obstacle fields (C, D), blocked pairs rank intervening holes in a chord-aligned frame and probe forward two-flank detours through midpoint or dual-shoulder stations (up to three contact pairs and twelve chains per edge), certifying continuous \(1.5\)\,m vehicle-center clearance along every concatenated leg.

\illustration{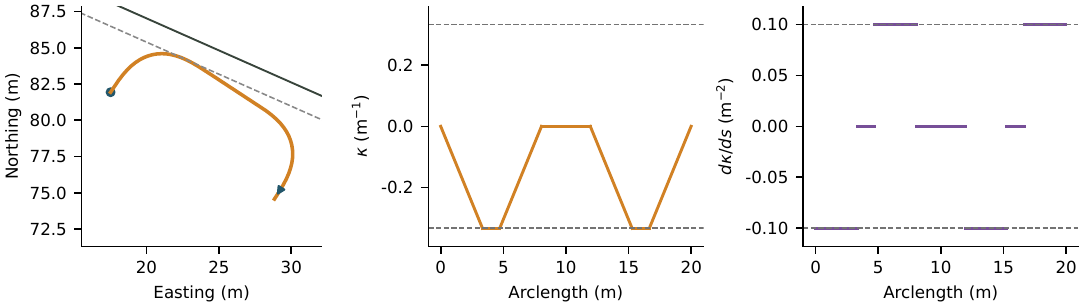}{Forward continuous-curvature row-end turn on family-A field 31285930 (zero-based segment 35, length 19.99\,m, median turn length on this route). Left: integrated center path inside the dashed 1.5\,m inset with certified vehicle-center clearance \(\ge 1.502\)\,m. Middle and right: curvature \(\kappa\) and slew \(d\kappa/ds\) versus arclength with kinematic limits (dashed).}{.92}

\subsection{Whole-route treatment accounting, selective search, and refinement}
Modifying a local maneuver changes field coverage wherever no retained pass sweeps the same patch. When a local edit replaces \(\gamma_{\rm old}\) with \(\gamma_{\rm new}\) using retained, deleted, and added footprint unions \(K,D,A\), the standard set-theoretic decomposition gives the exact coverage change
\serviceeq
crediting newly reached area \(G\) while penalizing area \(H\) covered uniquely by \(D\). Candidate edits query a spatial index over retained operations intersecting \(D\) to screen band debt \((u-0.01b)_+\) (band area \(b\), untreated area \(u\)) and (\ref{eq:delta}) before full-route kinematic and swept-area replay. Distance-and-heading scoring restricts trials to \(k\) successors across \(V\) visits and \(e\) contact trims---at most \(O(kVe)\) queries and \(O(kVeS)\) steering work per tier for per-query cost \(S\)---caching verified edges (\ref{eq:edge}) while preserving the verified incumbent:
\begin{itemize}
\item \emph{Convex (A):} reuses regular turn templates, resolves headland seams after initial ranking, checks (\ref{eq:contact}) on assembly, and skips wider search for that layout once target coverage is met.
\item \emph{Non-convex (B):} runs two-tier sparse beam search over disjoint windows, followed by anchor-preserving reversals, block shifts, contact shifts, and boundary-pass cropping.
\item \emph{Obstacle fields (C, D):} combines disjoint windows and flank detours with repair that splices unvisited fragments, adds supplementary strokes along deficient tips, pocket axes, or offset hole edges, and evaluates partial or closed boundary passes.
\end{itemize}
Algorithm~\ref{alg:search} and Table~\ref{tab:decision} summarize the workflow and ranking rules. Because C/D repair flags localized pockets (\(>180\,\text{m}^2\), or \(>36\,\text{m}^2\) enclosing a disc 3\,m in diameter), routes can exceed 99\% coverage with certified clearance while reporting unresolved local targets.

\begin{algorithm}[htbp]\small
\caption{Integrated contact-compatible swath routing and refinement}\label{alg:search}
\textbf{Input}\quad Field \(F\), vehicle limits, candidate directions, and wall-clock budget.\\
\textbf{Output}\quad Controls with verified vehicle-body clearance, whole-field metrics, and return status.
\begin{enumerate}
\item Construct candidate layouts, opposite directed visits, and tip windows per center-safe fragment; initialize prefixes.
\item For prioritized successors, test contacts \((t_i^+,t_j^-)\), integrate (\ref{eq:control}), certify continuous clearance in \(M\), and enforce (\ref{eq:contact}) (assembly check on A; disjoint windows on B--D).
\item Cache verified edges (\ref{eq:edge}); expand sequences or sparse beams, invoking asymmetric trims and flank detours (C, D) on blocked pairs.
\item Propose local edits and repair splices; screen by band debt and (\ref{eq:delta}), then replay complete-route motion and coverage on shortlisted candidates.
\item Update the incumbent when Table~\ref{tab:decision} improves; return verified controls and internal status diagnostics.
\end{enumerate}
\end{algorithm}

\begin{table}[htbp]\centering\small
\caption{Topology-specific route invariants and internal ranking rules. External evaluation applies a uniform \(\ge99\%\) whole-field coverage criterion.}\label{tab:decision}
\begin{tabularx}{\linewidth}{@{}p{.10\linewidth}*{2}{>{\raggedright\arraybackslash}X}@{}}\toprule
Family & Protected invariants & Internal candidate ranking order\\\midrule
A & Continuous clearance in \(M\) and forward stroke traversal; target attainment skips wider neighbor search for that layout. & Untreated area (residuals \(\le 9\times10^{-7}|F|\) tie), then operating time; headland refinement ranks coverage before time.\\
B & Satisfied bands, coverage floor (\(\le0.01\)\,pp below initial), qualification, and non-worsening excess deficit when incomplete. & Qualification, excess band deficit (if incomplete), operating time, and coverage; overlap savings guide edit packing before full re-ranking.\\
C, D & Continuous clearance, core visits, satisfied bands, service-floor coverage, and attained local service grade. & Acquisition maximizes visits; repair ranks local qualification, major/uncertain pocket counts and area, satisfied bands, band deficit, and total deficit, then operating time.\\\bottomrule
\end{tabularx}
\end{table}

\section{Experimental setup}
\paragraph{Prospective 40-field cohort and vehicle model.}
Before running either planner, we sampled 40 fields from \emph{EU field boundaries} v1 \cite{batic2024fields} across families A--D (10 per family; 3 in \([0.2,1)\), 4 in \([1,3)\), and 3 in \([3,8)\)\,ha; seed 2026112840), spanning 0.23--7.12\,ha. The first 1--3\,ha slot in each of C and D required at least two holes; the corresponding B slot required a hull deficit of at least 0.10. Prior development fields---including illustrative field 10798028 in Figure~\ref{fig:principle_en} and an earlier eight-field set---were excluded beforehand, and all 40 enrolled polygons were projected to metric coordinates without geometric repair. The reference vehicle moves forward only with a continuously active 6\,m centered bar, 1\,m circular body radius, 0.5\,m clearance margin (1.5\,m center inset), 3\,m minimum turning radius, 0.1\,m\(^{-2}\) maximum curvature rate, free terminal poses, no exterior turning space, and modeled speeds of 1.5\,m/s (rows, boundary, supplements) and 0.5\,m/s (turns, transfers). Each field ran single-threaded on an Apple M2 Mac mini under a 120\,s search budget.

\paragraph{Verification and attribution protocol.}
The proposed trajectories are evaluated through continuous control replay, while Fields2Cover trajectories are evaluated using exported discrete poses. An independent verifier replays proposed controls (\ref{eq:control}) to check position, heading, and curvature continuity, certify continuous \(\ge1.5\)\,m center clearance for the modeled circular vehicle body against the mapped 2D boundaries, and integrate and union swept footprints over \(F\). For Fields2Cover paths (0.01\,m sampling), a sampled center outside \(F\) or within 1.5\,m of any boundary establishes a detected clearance violation, whereas discrete paths without a sampled witness have unverified continuous feasibility. Finer sweep integration on the three proposed routes within 0.25\,pp of 99\% changed coverage by at most 0.0027\,pp and altered zero classifications. Attainment and planning wall time use all 40 fields (excluding shared footprint replay); metric distributions summarize returned routes. Sequential coverage attribution orders roles as working rows, row-end turns, transfers, boundary passes, and supplements.

\paragraph{External comparison with Fields2Cover 2.1.0.}
Primary stock Fields2Cover 2.1.0 \cite{f2c} uses a 6\,m constant headland setback, minimum-swath-count direction on a \(5^\circ\) grid, Snake ordering, and forward continuous-curvature Dubins steering under identical vehicle, kinematic, speed, and active-bar settings. \emph{Fields2Cover + driven boundary} connects a driven exterior boundary pass to the same stock interior via shared boundary and steering primitives (120\,s budget per stage). Sensitivity runs tested a 12\,m fixed setback and matched the proposed sweep direction at 6\,m and 12\,m. The evaluated constant-setback single-interior pipeline requires a non-empty, connected inset and synthesizes pose-to-pose turns without boundary rings.

\section{Results}
\subsection{Whole-field coverage and vehicle clearance}
\input{fields_en}

All 40 proposed routes passed continuous vehicle-body verification, and 39/40 attained \(\ge99\%\) coverage (Table~\ref{tab:fields}): 35 completed normally, four family-D fields covered 99.31--99.91\% with localized pocket targets unresolved, and one family-B field (75704024) returned its 98.04\% verified incumbent at the 120\,s deadline. Cohort medians were 99.93\% coverage (IQR 99.72--99.98\%), 5.97\,m$^2$ largest connected omission (0.93--18.84\,m$^2$), 2,546.4\,m/ha travel (2,221.2--3,070.6\,m/ha), 40.05\,min/ha operating time (31.84--54.87\,min/ha), and 21.67\,s planning time (8.62--37.88\,s). Figure~\ref{fig:paths_en} shows representative verified routes near family median complexity. The circular body cleared all mapped holes, while the 6\,m bar swept into hole interiors on all 20 C/D fields with zero coverage credit (Section~7.1).

\illustration{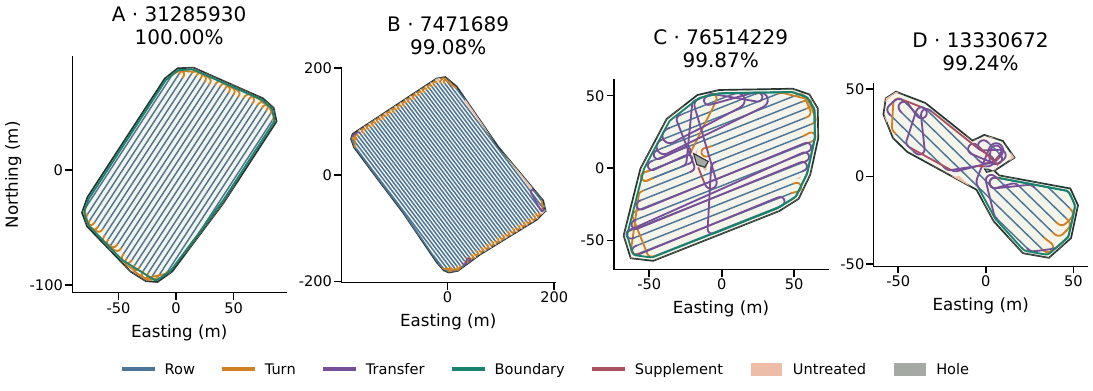}{Representative continuously verified routes near median family complexity, colored by motion role: A (31285930, 1.76\,ha, 100.00\%), B (7471689, 7.12\,ha, 99.08\%), C (76514229, 1.10\,ha, 99.87\%), and D (13330672, 0.38\,ha, 99.24\%). Open fields combine parallel rows, continuous-curvature turns, and perimeter passes; obstacle fields add curved flank transfers and supplementary strokes.}{.92}

\subsection{Non-row treatment attribution and repeated treatment}
Across the 40 proposed routes, non-row motion contributed a median 10.94\,pp of coverage beyond straight rows (IQR 7.49--15.49\,pp; mean 12.47\,pp; A/B median 8.91\,pp vs.\ C/D 12.01\,pp): sequentially, median gains were 6.97\,pp from row-end turns, 1.57\,pp from transfers, 1.79\,pp from boundary passes, and 0.02\,pp from supplements, recovering border and obstacle-flank strips beyond retracted row contacts. Unique repeated treatment had a median of 37.31\% (IQR 22.46--55.03\%) and cumulative excess 46.36\% (27.28--77.84\%), driven more by cross-role overlap (median 26.27\,pp) than within-role overlap (14.22\,pp). Working rows intersected most with transfers (median 10.05\% of field area), boundary passes (6.05\%), and turns (2.09\%). Within every size bin, obstacle fields (C/D) incurred higher median unique repeat and travel per hectare than open fields (A/B): 47.74\% vs.\ 39.84\% at 0.2--1\,ha, 59.77\% vs.\ 25.14\% at 1--3\,ha, and 31.88\% vs.\ 15.12\% at 3--8\,ha. Figure~\ref{fig:service_en} summarizes per-field coverage and cohort repeat distributions, with normalized distance and operating time plotted in the supplement.

\illustration{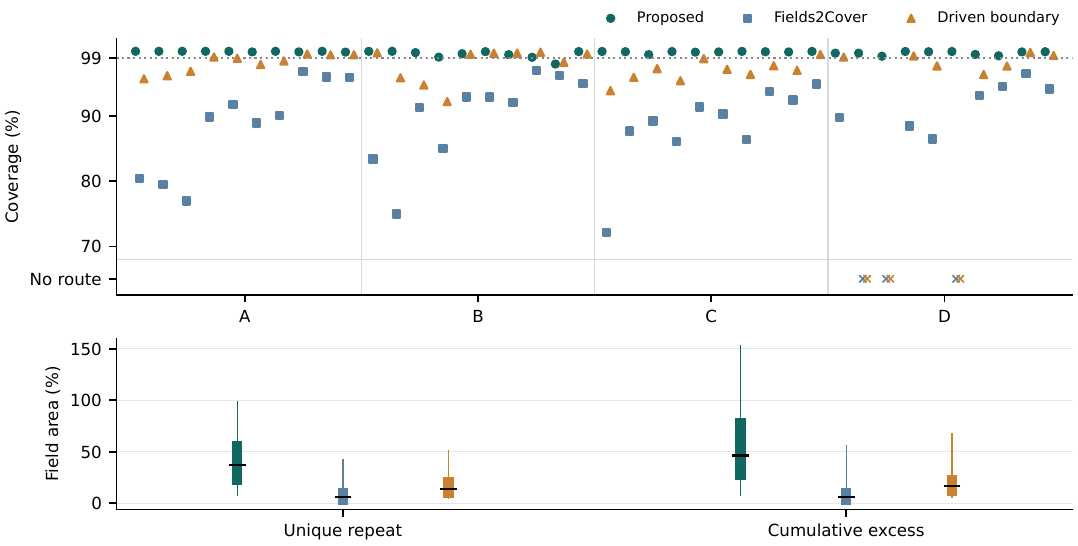}{Coverage and repeated treatment for the three primary arms across all 40 enrolled fields. Top: per-field coverage by family (A--D) relative to 99\%; \(\times\) marks three family-D fields where the 6\,m stock inset vanished or split. Bottom: returned-route distributions (median, IQR, range) of unique repeat and cumulative excess.}{.90}

\subsection{External comparison with Fields2Cover 2.1.0}
\input{baseline_en}

Both primary 6\,m Fields2Cover arms returned routes on \baseReturned{}/\baseN{} fields, failing on three family-D fields (74449814, 13330672, 3715360) with empty or split insets (Table~\ref{tab:baseline}). All \baseUnsafe{} returned routes in both external arms had detected clearance violations, with the deepest violation always on a turn and unchanged by adding the boundary pass: 35 exited \(F\) and two (A fields 36775506, 52209656) stayed inside \(F\) within the 1.5\,m margin. Across the 37 returned routes, median nominal coverage rose from 91.39\% (0/40 at \(\ge99\%\)) in stock form to 98.33\% (\baseHigh{}/40 at \(\ge99\%\)) with the driven boundary, giving a paired median gain of +\baseGain{}\,pp across the 37 common fields for +594.1\,m travel, +493.2\,s operating time, +7.26\,pp unique repeat, and +10.27\,pp cumulative excess while retaining interior violating turns. Because every returned route in both primary external arms violated the 1.5\,m modeled vehicle-body clearance criterion, these figures reflect nominal swept coverage rather than clearance-feasible attainment; at the same time, Table~\ref{tab:baseline} shows that the proposed planner incurs higher median travel, repeated treatment, modeled operating time, and planning time under the tested settings. At a 12\,m fixed setback, both direction policies returned 30/40 routes, with violations detected on 10/30 (minimum-count) and 14/30 (matched), unverified continuous clearance on the rest, and 0/40 reaching 99\%.

Figures~\ref{fig:external_en} and~\ref{fig:external_ac_en} illustrate one field per family, chosen from the 37 three-arm returns for geometric representativeness, normal planner completion, and clear local visibility of boundary and obstacle mechanisms under common full-field and zoom extents: non-convex notch and hole interactions in Figure~\ref{fig:external_en} (B 68975, D 38363201) and convex-exterior headland and central-hole interactions in Figure~\ref{fig:external_ac_en} (A 36775506, C 63713186).

\illustration[p]{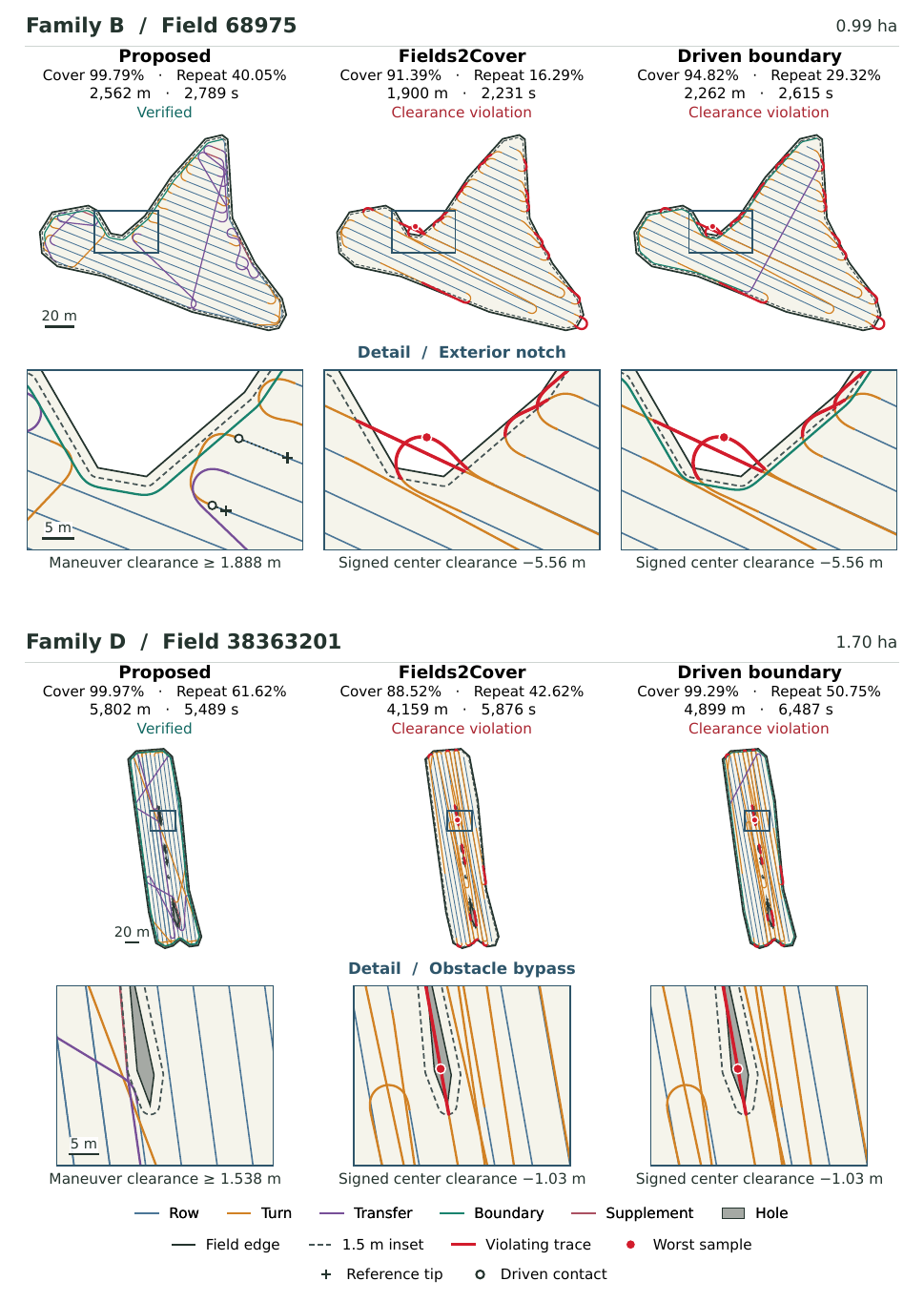}{Three-arm comparison on non-convex fields under matched overview and zoom extents (blue boxes). Top (family B, 68975, 0.99\,ha): an exterior notch splits passes; shifting adjacent contacts inward by 8.18\,m and 2.29\,m yields a verified turn (clearance \(\ge1.888\)\,m, 99.79\% coverage), whereas stock Fields2Cover (91.39\%) and driven-boundary augmentation (94.82\%) cross the notch (signed center clearance \(-5.56\)\,m). Bottom (family D, 38363201, 1.70\,ha): a verified curved transfer skirts a narrow obstacle (clearance \(\ge1.538\)\,m, 99.97\% coverage), whereas both external arms turn into the hole (\(-1.03\)\,m), with nominal coverage rising from 88.52\% in stock to 99.29\% with the driven boundary.}{.95}

\illustration[p]{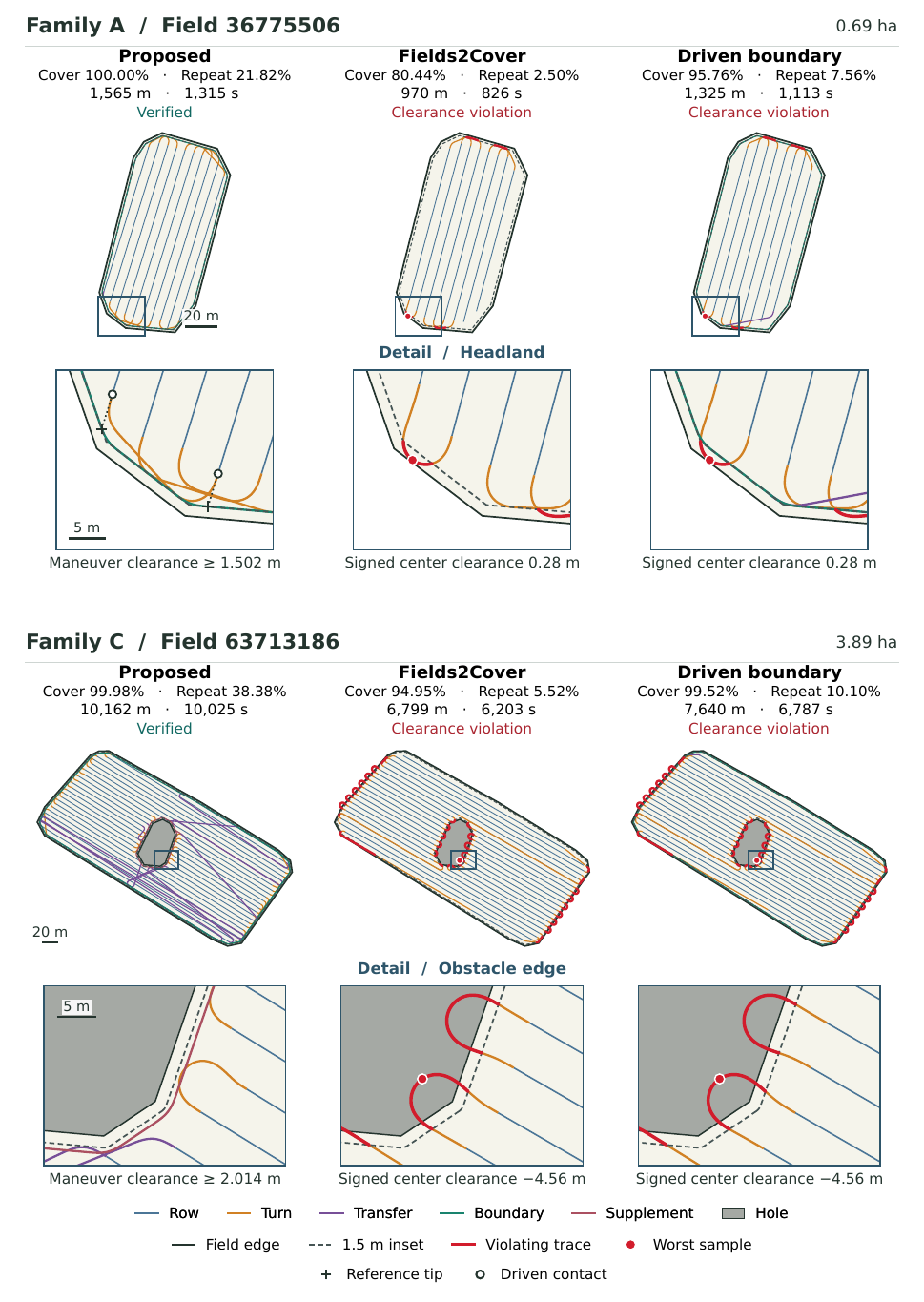}{Companion comparison on convex-exterior fields. Top (family A, 36775506, 0.69\,ha): retreating contacts by 4.61\,m and 4.84\,m near an angled headland maintains clearance \(\ge1.502\)\,m and 100.00\% coverage, whereas external turns stay inside \(F\) but encroach on the 1.5\,m margin (signed center clearance 0.28\,m; 80.44\% stock, 95.76\% with boundary, nominal). Bottom (family C, 63713186, 3.89\,ha): a verified row-end turn clears the central obstacle (\(\ge2.014\)\,m, 99.98\% coverage), whereas stock (94.95\% nominal) and driven-boundary (99.52\% nominal) turns loop into the hole (signed center clearance \(-4.56\)\,m).}{.95}

\section{Discussion}
Adjustable working contacts expose feasible in-field connections that fixed pass endpoints obscure. As captured by (\ref{eq:runway}) and visible on fields 36775506 and 68975, bounded curvature rate prevents a forward vehicle from turning sharply away from an obliquely approached border right at the boundary of \(M\). Uniform 6\,m or 12\,m setbacks sacrifice perimeter area globally yet still leave boundary-unaware turns crossing notches, corners, and holes, whereas per-pass contact adjustments create local turning clearance while preserving interior straight strokes. Simultaneously, the agricultural value of a turn depends on the land it treats, not only its travel cost: non-row motion supplied a median 10.94\,pp of coverage (6.97\,pp from turns) by sweeping border and obstacle-margin strips vacated by inward contact retreat.

Local route edits also alter coverage non-locally: reversing a pass or rerouting a connector can uncover a patch swept uniquely by the displaced segment, requiring the exact whole-route differential (\ref{eq:delta}) rather than local corner offsets. Complementarily, the paired driven-boundary experiment (+\baseGain{}\,pp coverage for +594.1\,m travel) shows that perimeter passes recover headland area at added travel and overlap cost without resolving infeasible interior turns. These comparisons concern the tested fixed-setback Fields2Cover configurations; other headland-generation options available in version 2.1.0, including ReqHL, were outside the present benchmark. Across size strata, internal obstacles fragment passes and force flank transfers (10.05\% row overlap) and hole-margin supplements, explaining why C/D fields consistently incur higher repeat and distance than A/B fields within a single unified planning framework.

\subsection{Scope and practical considerations}
Six modeling boundaries frame practical deployment: (i) trajectories are evaluated kinematically on mapped 2D polygons without terrain relief or online remapping; (ii) certified 1.5\,m clearance applies to the center path of the 1\,m circular vehicle body plus 0.5\,m margin against mapped 2D boundaries, whereas the 6\,m treatment bar is modeled for coverage without a collision-free implement envelope; (iii) mounted-implement clearance depends on hitch geometry and obstacle height---while the vehicle body cleared every hole, the 6\,m bar overhung mapped holes on all 20 obstacle fields (median 41.14\,m$^2$ in C, 11.98\,m$^2$ in D, zero coverage credit), so tall rigid obstacles require constraining the full implement envelope; (iv) geometric repeat (\(R_{\rm rep},R_{\rm exc}\)) measures swept overlap rather than chemical or seed dose under rate or section control; (v) field execution introduces tracking error, slip, and vehicle dynamics; and (vi) switching implements off during turns alters swept footprints and may favor different contact positions and route orders.

\section{Conclusion}
With a continuously active implement, working-pass endpoints govern both where a vehicle can turn and what land the connected trajectory treats. By combining adjustable working contacts, certified continuous-curvature connections and obstacle detours, and whole-route swept-area refinement, the proposed planner achieved continuously body-verified routes on all 40 prospectively sampled European fields and \(\ge99\%\) whole-field coverage on 39 (median 99.93\%), with non-row maneuvers contributing a median 10.94\,pp of coverage. Coupling turn feasibility with whole-route swept-area evaluation provides a practical approach for generating high-coverage agricultural routes with verified clearance of the modeled vehicle body under the stated geometric and kinematic assumptions.

\section*{Statements and Declarations}

\paragraph{Funding.}
No specific funding was received for this research.

\paragraph{Competing interests.}
The authors declare that they have no relevant financial or non-financial interests to disclose.

\paragraph{Author contributions.}
Wushuai Xue and Mohsen Jalaeian-Farimani contributed equally to the research overall, including conceptualization, methodology, validation, formal analysis, and interpretation of the results. Wushuai Xue took the lead in software implementation and preparation of the original manuscript draft. Mohsen Jalaeian-Farimani supervised the research and took the lead in reviewing and editing the final manuscript.

\paragraph{Data availability.}
The field boundary data used in this study originate from \emph{EU field boundaries}, version 1, by Matej Bati\v{c} (Sinergise Solutions) \cite{batic2024fields}. Adapted field maps follow the \href{https://creativecommons.org/licenses/by-sa/4.0/}{CC BY-SA 4.0} license. The 40-field selection manifest, per-field primary and sensitivity metrics, role-overlap tables, near-threshold integration checks, and normalized operational plots are included in the supplementary material accompanying this article.

\paragraph{Code availability.}
The code supporting the findings of this study is available from the corresponding author upon reasonable request.

\paragraph{Ethics approval.}
Not applicable. This study involved computational experiments using mapped field boundaries and did not involve human participants or animals.

\paragraph{Consent to participate.}
Not applicable.

\paragraph{Consent for publication.}
Not applicable.

\referenceend\end{document}

%% file: style.tex
\usepackage[a4paper,margin=23mm,top=23mm,bottom=22mm]{geometry}
\usepackage[T1]{fontenc}
\usepackage{lmodern}
\usepackage{amsmath,amssymb,booktabs,graphicx,tabularx,array,microtype,caption,xcolor,enumitem,float}
\usepackage[hidelinks]{hyperref}
\setlist{nosep,leftmargin=*}
\newcommand{\illustration}[4][htbp]{\begin{figure}[#1]\centering\includegraphics[width=#4\linewidth]{#2.pdf}\caption{#3}\label{fig:#2}\end{figure}}
\newcommand{\mathmodel}{\begin{equation}F=P\setminus \bigcup_j\operatorname{int}(O_j),\quad M=F\ominus B_{r+c},\quad p(s)\in M,\quad s\in[0,L].\label{eq:domain}\end{equation}}
\newcommand{\kinematics}{\begin{equation}p'=(\cos\psi,\sin\psi),\quad\psi'=\kappa,\quad |\kappa|\le R_{\min}^{-1},\quad |\kappa'|\le\sigma_{\max}.\label{eq:motion}\end{equation}}
\newcommand{\sweepmath}{\begin{equation}\mathcal T(\gamma)=\bigcup_{s\in[0,L]}\{p(s)+u\,n(s):|u|\le w/2\},\quad C(\gamma)=\frac{|F\cap\mathcal T(\gamma)|}{|F|},\quad n=(-\sin\psi,\cos\psi).\label{eq:sweep}\end{equation}}
\newcommand{\serviceeq}{\begin{align}
G&=F\cap[A\setminus(K\cup D)],& H&=F\cap[(D\setminus K)\setminus A],\nonumber\\
|F|\,[C(\gamma_{\rm new})-C(\gamma_{\rm old})]&=|G|-|H|.&&\label{eq:delta}
\end{align}}
\newcommand{\fragmath}{\begin{equation}F\cap\{p:p\cdot n_\phi=b_i\}=\bigcup_j I_{ij},\qquad B_{ij}=F\cap\big(I_{ij}\oplus[-w/2,w/2]n_\phi\big).\label{eq:frag}\end{equation}}
\newcommand{\clothoid}{\begin{equation}
\kappa(u)=k+\sigma u,\quad\psi(u)=\psi_0+ku+\tfrac12\sigma u^2,\quad p(u)=p_0+\int_0^u(\cos\psi(t),\sin\psi(t))\,dt .\label{eq:control}
\end{equation}}
\let\originalbibliography\thebibliography
\renewcommand{\thebibliography}[1]{\small\originalbibliography{#1}\setlength{\itemsep}{1.5pt}\setlength{\parskip}{0pt}}
\newcommand{\referenceend}{%
  \IfFileExists{references_resolved.tex}{%

\input{references_resolved.tex}  }{%
    \bibliographystyle{unsrt}%
    \bibliography{references}%
  }%
}
\date{}

%% file: numbers.tex
\newcommand{\baseN}{40}
\newcommand{\baseReturned}{37}

\newcommand{\baseGain}{7.25}
\newcommand{\baseUnsafe}{37}
\newcommand{\baseHigh}{15}

%% file: fields_en.tex
\begin{table}[htbp]\centering\small
\caption{Proposed planner performance across the four field geometry families ($n=10$ per family). Attainment counts routes with continuously verified vehicle-body clearance and whole-field coverage $\ge 99\%$. Coverage, unique repeat, and largest connected omission report medians across the ten returned routes in each family.}
\label{tab:fields}
\begin{tabular}{lrrrrrr}\toprule
Family & Enrolled & Returned & Attained & Coverage (\%) & Unique repeat (\%) & Largest omission (m$^2$)\\\midrule
A & 10 & 10 & 10 & 100.00 & 21.96 & 0.08\\
B & 10 & 10 & 9 & 99.71 & 25.14 & 12.71\\
C & 10 & 10 & 10 & 99.94 & 43.12 & 5.97\\
D & 10 & 10 & 10 & 99.81 & 46.13 & 10.50\\
\bottomrule\end{tabular}\end{table}

%% file: baseline_en.tex
\begin{table}[htbp]\centering\small
\caption{Primary comparison across the 40 enrolled fields. External configurations use fixed-setback Fields2Cover 2.1.0 (6\,m headland setback, minimum-swath-count direction, and Snake ordering). Coverage, repeat, distance, and operating time report medians across returned routes in each arm; planning wall time summarizes all 40 attempts. Because all 37 returned routes in both external arms have detected vehicle-body clearance violations, their coverage entries reflect nominal swept coverage.}
\label{tab:baseline}
\begin{tabular}{lrrr}\toprule
Metric & Proposed & Fields2Cover & Fields2Cover + driven boundary\\\midrule
Returned routes & 40/40 & 37/40 & 37/40\\
Coverage $\ge99\%$ & 39/40 & 0/40 & 15/40\\
Continuously verified & 40/40 & 0/40 & 0/40\\
Detected clearance violations & 0/40 & 37/40 & 37/40\\
Coverage (\%) & 99.93 & 91.39 & 98.33\\
Unique repeat (\%) & 37.31 & 5.86 & 13.93\\
Cumulative excess (\%) & 46.36 & 5.86 & 16.31\\
Distance (m/ha) & 2,546.4 & 1,689.2 & 2,023.9\\
Operating time (min/ha) & 40.05 & 26.45 & 31.49\\
Planning wall time (s) & 21.67 & 0.12 & 0.35\\
\bottomrule\end{tabular}\end{table}